%% file: main.tex
\documentclass[letterpaper,twocolumn,10pt]{article}

\usepackage{usenix}

\usepackage{graphicx}
\usepackage{amsmath}
\usepackage{amssymb}
\usepackage{titlesec}
\usepackage{tabularx}
\usepackage{booktabs}
\usepackage{array}
\usepackage{caption}
\usepackage{enumitem}
\usepackage{etoolbox}
\usepackage[normalem]{ulem}

\titleformat{\section}
  {\bfseries\fontsize{12pt}{14pt}\selectfont}
  {\thesection}{1em}{}

\titleformat{\subsection}
  {\bfseries\fontsize{11pt}{13pt}\selectfont}
  {\thesubsection}{1em}{}

\titlespacing*{\section}{0pt}{1.5ex plus 0.3ex minus 0.2ex}{0.8ex plus 0.1ex}
\titlespacing*{\subsection}{0pt}{1.2ex plus 0.2ex minus 0.2ex}{0.5ex plus 0.1ex}

\newcolumntype{Y}{>{\centering\arraybackslash}X}
\newcolumntype{C}[1]{>{\centering\arraybackslash}m{#1}}
\newcolumntype{L}[1]{>{\raggedright\arraybackslash}p{#1}}
\AtBeginEnvironment{tabular}{\fontsize{7.8pt}{8.8pt}\selectfont}
\AtBeginEnvironment{tabularx}{\fontsize{7.8pt}{8.8pt}\selectfont}

\hypersetup{
  pdftitle={Unifying Mixed-Precision KV Cache Policies for LLM Serving with Allotrope},
  pdfauthor={Minghao Gan, He Sun, Yapeng Jiang, Chuan Wu, Shinan Liu}
}

\begin{document}

\date{}

\title{Unifying Mixed-Precision KV Cache Policies for LLM Serving with Allotrope}

\author{
  {\large\normalfont Minghao Gan\quad He Sun\quad
    Yapeng Jiang\textsuperscript{\textdagger}\quad Chuan Wu\quad Shinan Liu}\\[4pt]
  {\normalsize\normalfont The University of Hong Kong\qquad
    \textsuperscript{\textdagger}Sun Yat-sen University}
}

\maketitle

\input{sections/00_abstract}
\input{sections/01_introduction}
\input{sections/02_background}
\input{sections/03_motivation}
\input{sections/04_overview}
\input{sections/05_design}

\input{sections/06_implementation}
\input{sections/07_evaluation}
\input{sections/08_related_work}

\input{sections/09_conclusion}

\bibliographystyle{plain}
\bibliography{references}
\end{document}

%% file: sections/00_abstract.tex
\begin{abstract}

Long-context workloads, e.g., multi-turn dialogue, RAG, and agentic tasks, inflate KV cache memory and limit serving performance. Mixed-precision KV cache quantization policies save memory by keeping sensitive regions in high precision and insensitive ones in low precision. However, existing implementations rarely turn memory savings into serving gains, often lagging behind production engines. This gap arises because dynamic, heterogeneous KV caches break homogeneous storage and compute designs, forcing each policy into a custom backend that loses engine optimizations.

We present \textsc{Allotrope}, a unified layer that supports mixed-precision policies on production engines without per-policy re-engineering. A format abstraction represents policies uniformly and decouples them from a shared backend, based on the insight that they are combinations of four precision dimensions. Behind this abstraction, unified slab storage dynamically shares GPU memory across heterogeneous pages mapped by a virtual page table. A composable attention backend reuses FlashAttention and FlashInfer for native formats while switching non-native formats between fused decode and native prefill. We integrate \textsc{Allotrope} into vLLM and SGLang and evaluate nine policies across four models and two GPU platforms. Against FP8 production baselines, policies running on \textsc{Allotrope} deliver up to 3.81$\times$ higher throughput, sustain up to 1.84$\times$ higher request rates under 90\% latency SLOs, and reduce P90 TTFT and TPOT by up to 53.2$\times$ and 6.05$\times$. Compared to their original open-source implementations, they achieve 7.2--46.4$\times$ higher throughput while preserving accuracy.

\end{abstract}

%% file: sections/01_introduction.tex
\section{Introduction}
\label{sec:introduction}

Large language model (LLM) applications are shifting from simple chatbots into complex agents that reason over extended contexts~\cite{deepseekr1, yang2025qwen3}, invoke tools~\cite{schick2023toolformer, yao2023react}, and interact with their environments across multiple rounds~\cite{sweagent, jimenez2024swebench}. The contexts of agent workloads grow much longer than those of earlier chatbot workloads, and the correspondingly larger KV caches require much more memory in a serving system~\cite{pagedattention, infinigen, mooncake}. Since GPU memory is fixed, larger KV caches leave room for fewer concurrent requests~\cite{yu2022orca}; in multi-turn sessions, %
cached prefixes have to be evicted, forcing long-context recomputation~\cite{zheng2024sglang, lmcache}. This constraint can reduce batching opportunities and restrict serving performance~\cite{agrawal2024sarathi, sun2024llumnix}.

KV cache quantization eases this memory pressure by representing KV cache tensors with fewer bits, reducing memory consumption at the potential cost of output quality~\cite{kivi, survey_kvquant}. Mixed-precision quantization addresses this trade-off by keeping sensitive cache regions at higher precision while compressing insensitive ones. Existing works provide innovative policies to identify which parts of the cache can be quantized without degrading accuracy, offering different trade-offs between memory consumption and output quality~\cite{kivi, cocktail, triaxialkv, survey_mixkvq, diffkv, survey_kvtuner}. %
We observe that these policies are different combinations of the same four dimensions of precision choice: token positions, model layers, attention heads, and components within each head (\autoref{sec:motivation-precision}). Each policy uses a subset of these dimensions and differs mainly in how it selects regions along each dimension and when its choices take effect.

\begin{figure}[t]
    \centering
    \includegraphics[width=\linewidth]{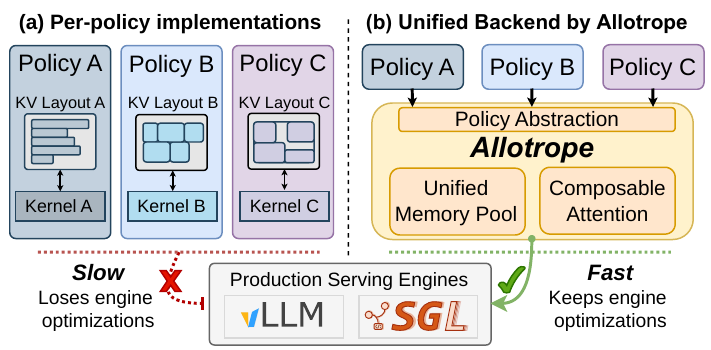}
    \caption{Allotrope is a unified layer that connects diverse mixed-precision policies to mainstream serving engines.}
    \label{fig:intro1}
\end{figure}

The memory savings achieved by these policies do not necessarily translate into higher serving throughput~\cite{gao2025rethinking}. Under the same model, workload, and KV cache memory budget (\autoref{sec:motivation-throughput}), the original implementations of four representative policies~\cite{triaxialkv, diffkv, kivi, survey_mixkvq} support 1.4--4.2$\times$ as many concurrent requests as stock vLLM-BF16~\cite{pagedattention}, yet reach only 0.49--0.97$\times$ its output throughput. This %
brings up a key observation: these diverse mixed-precision policies run into the same backend %
inefficiencies in storing heterogeneous caches and computing attention over them. For cache storage, fixed memory partitions can leave capacity unused as demand shifts across formats, while cache layouts tied to individual policies complicate integration with paged cache management. For computation, attention over mixed formats can incur additional dequantization, copying, and runtime preparation costs.

\looseness=-1
Together, these observations motivate a unified backend that separates precision policies from cache storage and attention execution. Policies express their decisions through a common abstraction along the four dimensions, while the backend dynamically shares memory across variable-size formats and executes attention over their mixture. A new policy can then reuse existing format implementations and add only the formats it requires without rebuilding a new backend on its own.

Realizing this separation presents three challenges. First, \textbf{how can a common abstraction express diverse, dynamic policies while keeping the backend policy-agnostic?} Policies assign precision across four dimensions and trigger conversions at runtime; the abstraction must map them onto uniform backend operations without coupling policies into the serving backend. Second, \textbf{how can heterogeneous caches dynamically share memory under paged cache management?} Formats differ in page size due to their encodings and metadata, while demand shifts as requests arrive and convert cache; the backend must share capacity without breaking a serving engine's paged cache management. Third, \textbf{how can heterogeneous attention run efficiently while reusing existing optimized kernels?} Native libraries such as FlashAttention~\cite{flashattention} and FlashInfer~\cite{flashinfer} expect a single native format (e.g., BF16 or FP8), whereas a request mixes them with non-native formats (e.g., INT2 or INT4). The backend should reuse native libraries while integrating non-native formats across decoding and prefill. Across these challenges, engine-specific hooks must stay confined to a thin adaptation layer so the backend accommodates evolving engines and kernel changes with limited modification.

To address these challenges, we present \textsc{Allotrope}, a unified layer for mixed-precision KV caches in LLM serving. \textsc{Allotrope} %
introduces a Policy Abstraction (\autoref{sec:design-format}): formats and format assignments that represent diverse policies uniformly, while $\mathit{observe}$ and $\mathit{convert}$ primitives execute them at runtime. Building on this abstraction, Unified Slab Storage (\autoref{sec:design-slab}) manages heterogeneous pages in a shared slab-based memory pool. Each slab is a fixed-size memory region assigned to one format and can be reassigned after its pages are released, allowing capacity to shift with demand. A virtual page table separates logical block identities from physical placement. %
Composable Attention (\autoref{sec:design-attention}) uses a Mixed-Attention Wrapper to partition computation across token and head dimensions behind a uniform consumer interface and merge partial outputs. For non-native formats, a Dual-Path Consumer selects between two paths by query count: bandwidth-bound decoding runs an in-register fused decode kernel to save memory bandwidth, whereas compute-bound prefill uses streaming restore with native kernels. \textsc{Allotrope} integrates these components with serving engines through a Thin Engine Adapter (\autoref{sec:implementation}) and an asynchronous policy frontend.

\noindent In summary, our contributions are:\par
\nopagebreak

\noindent
$\triangleright$ \textbf{We introduce a unified abstraction for mixed-precision policies.} Formats and format assignments express precision across token, head, layer, and intra-head dimensions, while separate $\mathit{observe}$ and $\mathit{convert}$ primitives read runtime signals and trigger format conversions, allowing policies to share backend implementations.

\noindent
$\triangleright$ \textbf{We design a slab-based storage system for heterogeneous KV caches.} We dynamically share capacity across variable page sizes and coordinate conversion and compaction with virtual page mappings, while staying compatible with the engine's logical block management.

\noindent
$\triangleright$ \textbf{We design a composable attention backend for mixed-format KV caches.} We compose native and custom kernels via a uniform consumer interface, Mixed-Attention Wrapper, so policies share implementations, and route non-native formats by query count to preserve decoding and prefill performance in a Query-Aware Dual-Path Consumer template.

\noindent
$\triangleright$ \textbf{We integrate \textsc{Allotrope} into vLLM~\cite{pagedattention} and SGLang~\cite{zheng2024sglang} via a thin adaptation layer and evaluate nine mixed-precision policies across two GPU platforms.} Against FP8 production baselines, policies on \textsc{Allotrope} deliver up to 3.81$\times$ higher throughput, sustain up to 1.84$\times$ higher request rates under 90\% latency SLOs (1.58$\times$ on SGLang), and reduce P90 time-to-first-token (TTFT) and time-per-output-token (TPOT) by up to 53.2$\times$ and 6.05$\times$. Compared to their original open-source implementations, we achieve 7.2--46.4$\times$ throughput while preserving accuracy.

%% file: sections/02_background.tex
\section{Background}
\label{sec:background}
In this section, we introduce KV Cache in serving systems and the approaches to handle high memory pressure.
\subsection{KV Cache in Serving Systems}
\label{sec:background-serving}

\begin{table*}[t]
\centering
\caption{Precision allocation across four dimensions and original-implementation support. PagedAttention: block-table paged storage; FlashAttention: online-softmax directly over low-precision cache ($\circ$: only after dequantizing to high precision).}
\label{tab:precision-allocation}
\begingroup\fontsize{7.8}{8.8}\selectfont
\setlength{\tabcolsep}{3pt}
\renewcommand{\arraystretch}{1.10}
\begin{tabular*}{\textwidth}{@{\extracolsep{\fill}}l*{9}{c}@{}}
\toprule
\textbf{Allocation} & \shortstack{\textbf{KIVI}\\\cite{kivi}} &
\shortstack{\textbf{Cocktail}\\\cite{cocktail}} & \shortstack{\textbf{TriAxialKV}\\\cite{triaxialkv}} &
\shortstack{\textbf{MixKVQ}\\\cite{survey_mixkvq}} & \shortstack{\textbf{DiffKV}\\\cite{diffkv}} &
\shortstack{\textbf{ZipCache}\\\cite{survey_zipcache}} & \shortstack{\textbf{MiKV}\\\cite{survey_mikv}} &
\shortstack{\textbf{KVTuner}\\\cite{survey_kvtuner}} & \shortstack{\textbf{vLLM FP8}\\\cite{survey_vllmlayers}} \\
\midrule
Token-wise & \checkmark & \checkmark & \checkmark & \checkmark & \checkmark & \checkmark & \checkmark & \checkmark & -- \\
Head-wise & -- & -- & -- & \checkmark & \checkmark & \checkmark & \checkmark & -- & -- \\
Layer-wise & -- & -- & -- & \checkmark & \checkmark & \checkmark & \checkmark & \checkmark & \checkmark \\
Intra-head & \checkmark & -- & -- & \checkmark & \checkmark & -- & -- & \checkmark & -- \\
\midrule
PagedAttention & -- & -- & \checkmark & -- & \checkmark & -- & -- & -- & \checkmark \\
FlashAttention & -- & -- & \checkmark & \checkmark & -- & $\circ$ & -- & $\circ$ & \checkmark \\
\bottomrule
\end{tabular*}
\endgroup
\end{table*}

Autoregressive Large Language Models (LLMs) generate tokens sequentially via attention~\cite{vaswani2017attention} over prior context. For one attention head at position $t$, the output is
\[
o_t = \operatorname{softmax}\!\left(\frac{q_t K_{\le t}^{\mathsf{T}}}{\sqrt{d}}\right)V_{\le t},
\]
where $q_t$ is the current query, $K_{\le t}$ and $V_{\le t}$ contain keys and values through position $t$, and $d$ is the head dimension. Caching keys and values avoids recomputation~\cite{pope2023efficiently}: prefill populates the KV cache for input tokens, and decoding steps append new tokens' key and value while reading the cache~\cite{zhong2024distserve, agrawal2024sarathi, patel2024splitwise}.

Serving engines batch variable-length requests whose KV caches grow during decoding~\cite{yu2022orca}; preallocating contiguous max-length buffers causes internal fragmentation and limits batch capacity in GPU memory. PagedAttention~\cite{pagedattention} divides each KV cache into fixed-length token blocks mapped to non-contiguous physical pages via a block table. Pages are allocated and reclaimed on demand, confining waste to partially filled final blocks while attention kernels read KV pages through that table. Building on logical block management (block tables~\cite{pagedattention} or prefix trees~\cite{zheng2024sglang}), engines apply prefix caching to reuse shared-prefix blocks across requests and multi-turn sessions, skipping redundant prefill~\cite{gim2024prompt, zheng2024sglang, gao2024cachedattention}. In multi-turn and agentic workloads, prefix residency in GPU memory governs time-to-first-token (TTFT) and serving throughput; once capacity fills, prefix eviction forces expensive long-context prefill recomputation~\cite{lmcache, mooncake}.

\subsection{Memory Pressure and Mitigation}
\label{sec:background-memory}

Modern LLM workloads expand context length: reasoning models generate extended reasoning sequences~\cite{deepseekr1, yang2025qwen3}, while agents accumulate multi-turn histories such as a coding agent's file edits and test results~\cite{sweagent, jimenez2024swebench, inferact2026codex}. As active requests accumulate longer contexts across a batch, their KV caches quickly exhaust the fixed GPU memory budget, limiting concurrency, prefix residency, and throughput~\cite{pagedattention, mooncake, yu2026prism}.

Three approaches mitigate this pressure. \textbf{Offloading} moves the KV cache to CPU memory or lower storage tiers and fetches it on demand, extending capacity beyond the GPU at the cost of transfer overhead~\cite{flexgen, infinigen, lmcache, mooncake}. \textbf{Pruning} evicts lower-importance KV cache entries, reducing storage and attention work at the risk of quality loss~\cite{h2o, snapkv, xiao2024efficient, tang2024quest, liu2023scissorhands, adnan2024keyformer}. \textbf{Quantization} represents the KV cache with fewer bits~\cite{kivi, survey_kvquant, qserve, survey_zipcache, zhao2024atom, survey_skvq, zandieh2025qjl}. A general form of scaled quantization is
\[
c = Q_f\!\left(\frac{x}{s}\right),
\qquad
\hat{x} = s c,
\]
where $Q_f$ maps a scaled value to a low-precision format $f$, $s>0$ is a scaling factor, and $\hat{x}$ approximates $x$. In practice, a scaling factor is shared across a fixed-size group of KV entries; storing these scales adds metadata, while quantization incurs approximation error and format-dependent encoding and read overhead. Native (hardware-supported) formats (e.g., BF16, FP16, and FP8)~\cite{survey_vllmlayers} run efficiently on GPU Tensor Cores via attention libraries such as FlashAttention~\cite{flashattention} and FlashInfer~\cite{flashinfer}. In contrast, non-native low-bit formats (e.g., INT2, INT4, and asymmetric K/V or channel-grouped encodings)~\cite{kivi, survey_kvquant, survey_mixkvq, triaxialkv} compress caches further but lack native hardware support, requiring software unpacking and dequantization before or during attention~\cite{qserve, survey_kvtuner}.

%% file: sections/03_motivation.tex
\section{Motivation and System Challenges}
\label{sec:motivation}
We motivate the need for a unified backend across mixed-precision KV cache policies and identify key challenges.
\subsection{Mixed-Precision KV Cache Policies}
\label{sec:motivation-precision}

Uniform KV cache quantization simplifies deployment and reduces storage, but can degrade accuracy at low bit-widths~\cite{li2024evaluating, liu2025quantization}. Mixed-precision KV cache quantization has therefore become an active area of research: many recent methods address this trade-off by keeping sensitive cache regions at higher precision while compressing the rest more aggressively (\autoref{tab:precision-allocation}). We organize these policies along four dimensions: token-wise, head-wise, layer-wise, and intra-head allocation.

\textbf{Token-wise} policies vary precision across token positions, keeping recent tokens, relevant chunks, or tagged segments at higher precision~\cite{kivi, cocktail, triaxialkv}. \textbf{Head-wise} policies assign precision independently per KV head; DiffKV, ZipCache, and MiKV, for example, retain distinct high-precision token sets per head based on attention importance~\cite{diffkv, survey_zipcache, survey_mikv}. \textbf{Layer-wise} policies vary precision across model layers, either through per-layer sensitivity budgets~\cite{survey_kvtuner, survey_vllmlayers} or per-layer dynamic selection~\cite{survey_mixkvq, diffkv, survey_zipcache, survey_mikv}. \textbf{Intra-head} policies split precision within a head, assigning different bit-widths to keys and values~\cite{kivi, diffkv, survey_kvtuner} or preserving sensitive key channels at higher precision~\cite{survey_mixkvq}.

\noindent \textbf{\uline{Insight 1: Mixed-precision policies are combinations of precision choices along the four dimensions.}} As~\autoref{tab:precision-allocation} shows, existing policies combine overlapping subsets of these dimensions and differ mainly in how they select regions and trigger conversions. Expressing these choices and triggers through a unified abstraction can let diverse policies share one backend instead of rebuilding their own, reducing per-policy engineering effort and letting every policy inherit shared storage and kernel optimizations.

\subsection{Gaps Between Algorithm and System}
\label{sec:motivation-throughput}

\begin{figure}[!t]
\centering
\includegraphics[width=\linewidth]{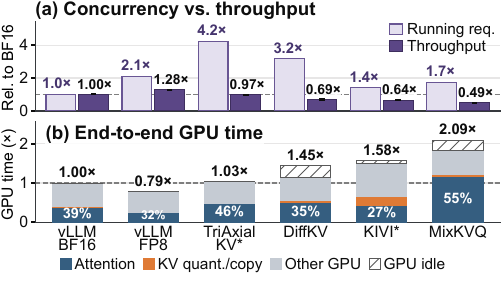}
\caption{Serving profile of vLLM and mixed-precision systems (*: local adaptations). (a)~Concurrency and throughput. (b)~GPU time breakdown; percentages show attention share.}
\label{fig:motivation-gap}
\end{figure}

Mixed-precision quantization is expected to %
enable a smaller KV cache %
to serve larger batches with higher serving throughput. To test whether existing designs achieve this gain, we compare four representative mixed-precision implementations with stock vLLM (vLLM-BF16 and vLLM-FP8) on Qwen3-8B using one RTX~PRO~6000 Blackwell GPU and a 32~GiB KV budget. The workload replays 256 SWE-agent histories~\cite{nebius_swe_agent_trajectories}. Although every mixed-precision system sustains 1.4--4.2$\times$ the concurrent requests of vLLM-BF16 (\autoref{fig:motivation-gap}(a)), output throughput drops to 0.49--0.97$\times$ that of vLLM-BF16. In contrast, vLLM-FP8 pairs FP8 caches with PagedAttention and native FP8 attention kernels, turning 2.1$\times$ concurrency into 1.28$\times$ vLLM-BF16 throughput.

\noindent \textbf{\uline{Insight 2: The serving gap comes from storage and computation inefficiencies common to all policies.}} Although these four implementations follow different precision policies, their performance degradation traces back to the same two sources: storing caches whose formats differ in page size and change in demand, and computing attention over a mixture of formats.

\begin{figure}[t]
\centering
\includegraphics[width=\linewidth]{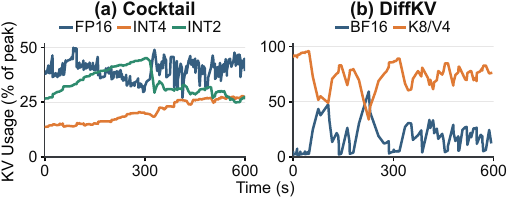}
\caption{Per-format KV cache memory usage (\% of peak total) over a 600~s multi-turn Codex trace. (a)~Cocktail and (b)~DiffKV}
\label{fig:kvcache_budget}
\end{figure}

\textbf{Heterogeneous storage.} Different formats in mixed-precision policies require pages of different byte sizes due to distinct bit-widths and quantization metadata, while each format's demand fluctuates as requests arrive, generate tokens, convert pages, and finish (\autoref{fig:kvcache_budget}). Dividing memory into fixed per-format partitions leaves one format starved while another sits idle: on multi-turn Codex traces, even sizing each partition to its own format's peak (an oracle setting) requires 23--55\% more KV memory than the peak combined usage. Worse, most original implementations bypass PagedAttention and manage per-format tensors directly; KIVI~\cite{kivi}, for example, grows quantized history by concatenating and copying live tensors. Apart from vLLM-FP8, only TriAxialKV and DiffKV store caches in paged blocks (\autoref{tab:precision-allocation}). Abandoning logical block management carries high system costs: beyond copying and memory fragmentation, custom tensor caches break the block-table and prefix-tree sharing needed for multi-turn prefix caching and prevent reusing production engine optimizations such as continuous batching, chunked prefill, and CUDA graphs---inflating KIVI's other GPU compute to 1.41$\times$ vLLM-BF16 in~\autoref{fig:motivation-gap}(b).

\textbf{Heterogeneous computation.} Production attention libraries such as FlashAttention and FlashInfer optimize for a single native format per call, whereas mixed-precision requests combine native and non-native formats. This mismatch forces existing implementations into a dilemma. Restoring the cache to high precision to reuse native kernels adds memory traffic and temporary buffers that erode quantization's bandwidth and capacity gains, as in ZipCache and KVTuner (\autoref{tab:precision-allocation}). Conversely, writing a custom attention kernel per policy locks execution to one mixture and lags behind native libraries that evolve across GPU generations; apart from vLLM-FP8, only TriAxialKV and MixKVQ apply online-softmax directly to low-precision caches. In~\autoref{fig:motivation-gap}(b), these custom paths erase compression's concurrency gains: custom attention runs 1.7--4.6$\times$ slower than native vLLM-FP8, while explicit KV dequantization/copy and GPU idle stalls (up to 20.9\%) push total GPU time above vLLM-BF16.

Both bottlenecks stem from the same root cause: existing implementations tightly couple precision policies with cache layouts, attention paths, and runtimes. As a result, each method re-solves the same two backend problems separately and loses the paged storage and kernel optimizations of production serving engines~\cite{gao2025rethinking}.

\subsection{Design Challenges}
\label{sec:motivation-challenges}

To break this coupling, Insights~1 and~2 motivate a universal %
backend that separates precision policies from their execution: policies express decisions along the four dimensions through a common interface, while the backend %
handles storage and attention once per format inside existing serving engines. Realizing such a backend presents three challenges.

\textbf{Challenge 1: How to express diverse, dynamic policies while keeping the backend policy-agnostic?} Policies differ in what precision they assign across dimensions and when they trigger conversions from external or internal signals. Yet a shared backend must map these choices and transitions onto uniform storage and attention operations. The abstraction must therefore capture both choices and timing without coupling policies into the serving backend or blocking execution.

\textbf{Challenge 2: How to manage heterogeneous KV cache storage while remaining compatible with PagedAttention?} Conventional paged allocators assume uniform-size pages, whereas mixed-precision caches span variable-size pages whose per-format demand shifts dynamically during serving. The backend must share physical memory across formats without breaking logical block management.

\textbf{Challenge 3: How to compute mixed-precision attention while reusing existing optimized kernels?} FlashAttention and FlashInfer accept one native format per call, whereas mixed-precision requests dynamically mix native and non-native formats in one step. Restoring the cache to native formats erodes quantization's bandwidth savings, whereas deploying custom kernels per policy sacrifices library optimizations and cross-policy reuse. The backend must combine native kernels with reusable custom kernels while limiting conversion and merging overhead.

Beyond these challenges, since serving engines and attention libraries evolve rapidly, engine-specific hooks must stay confined to a thin adaptation layer, so the core backend tracks new engine releases with limited modification.

%% file: sections/04_overview.tex
\section{\textsc{Allotrope} Overview}
\label{sec:overview}

\begin{figure}[t]
\centering
\includegraphics[width=\linewidth]{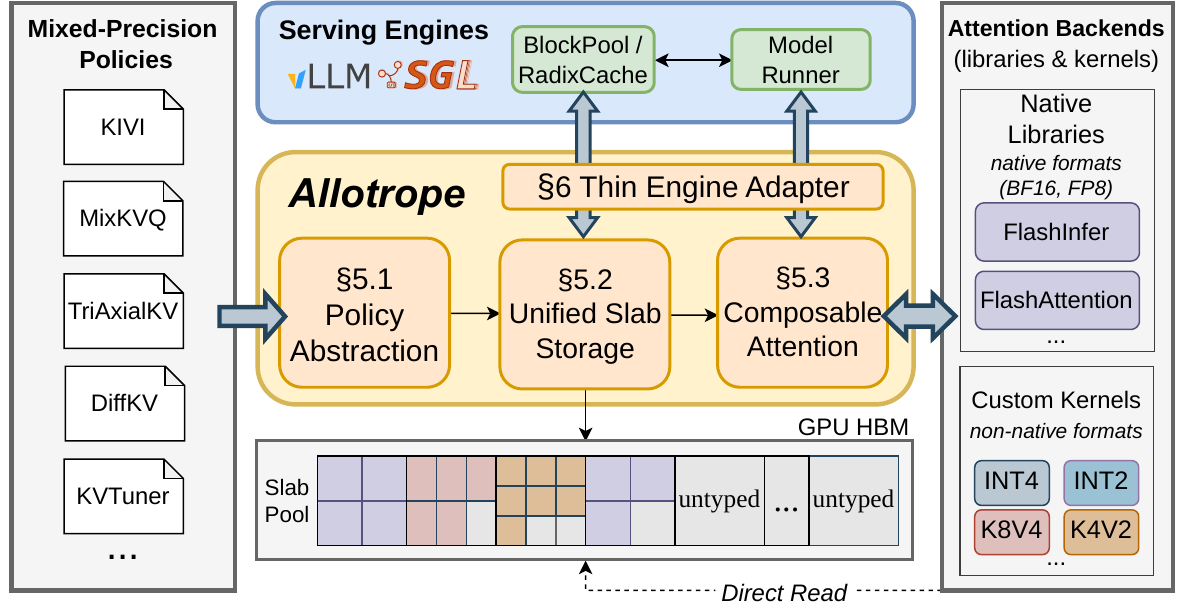}
\caption{\textsc{Allotrope} bridges mixed-precision policies, serving engines, and attention backends as a unified layer.}
\label{fig:overview}
\end{figure}

We present \textsc{Allotrope}, a unified layer that separates mixed-precision KV cache policies from serving engines and attention backends (\autoref{fig:overview}). It first decouples policy decisions from backend execution and then resolves storage and computation heterogeneity independently behind uniform interfaces.

First, Policy Abstraction (\autoref{sec:design-format}) represents multi-dimensional precision choices with formats and format assignments, and controls changes via asynchronous $\mathit{observe}$ and $\mathit{convert}$ primitives. This abstraction isolates policy decisions from backend execution. Second, Unified Slab Storage (\autoref{sec:design-slab}) divides the KV memory pool into equal-sized slabs, dynamically allocating and reclaiming untyped slabs across variable-size page formats, and maps logical block IDs to physical slots via a virtual page table (VPT). Third, Composable Attention (\autoref{sec:design-attention}) partitions and merges attention across formats through a Mixed-Attention Wrapper behind a uniform consumer interface, reusing native libraries (FlashAttention, FlashInfer) for native formats. For non-native formats, a Query-Aware Dual-Path Consumer template routes decode to fused in-register kernels and prefill to streaming restore with native libraries. Finally, the Thin Engine Adapter (\autoref{sec:implementation}) hooks block management and the Model Runner in vLLM and SGLang without modifying upstream code.

%% file: sections/05_design.tex
\section{System Design}
\label{sec:design}
Now, we describe the detailed designs of \textsc{Allotrope}.
\subsection{Policy Abstraction}
\label{sec:design-format}

\textsc{Allotrope} separates mixed-precision policies from backend storage and computation. A policy decides what representation each part of the cache uses and when to convert it based on runtime signals such as request context, cache state, or attention scores. In contrast, the backend only stores, produces, and consumes each representation. \textsc{Allotrope} captures this separation with two objects: \emph{formats}, which define how a page is represented, and a \emph{format assignment}, which decides which format each page uses. Policies act on these objects through two primitives: $\mathit{observe}$, which reads signals, and $\mathit{convert}$, which requests changes to the format assignment.

\begin{figure}[t]
\centering
\includegraphics[width=\linewidth]{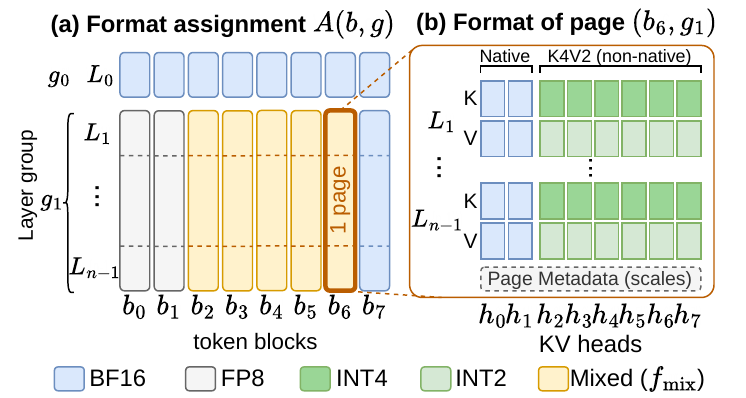}
\caption{Logical format assignment of an example policy. (a)~$A(b,g)$ for an $n$-layer model. (b)~Logical view of page $(b_6,g_1)$. Pages are drawn at equal size for alignment; physical page sizes differ across formats.}
\label{fig:format-model}
\end{figure}

A \textbf{format} defines how a page is encoded, ranging from uniform encodings such as BF16 and FP8 to mixed-precision encodings such as $f_{\mathrm{mix}}$ in~\autoref{fig:format-model}(b). Within a page, a format can encode different KV heads differently and leaves intra-head structure open, such as separate encodings for keys and values or for channel groups. Each format provides a \emph{page layout}, which fixes data and metadata placement such as scales or per-token marks and thereby the page size; a \emph{producer}, which wraps conversion kernels behind a uniform interface to generate its pages; and a \emph{consumer}, which wraps native or custom attention kernels behind a uniform interface to execute heterogeneous attention (\autoref{sec:design-attention}). Any encoding providing these three components can serve as a format.

A \textbf{format assignment} decides how page precision varies across layers and tokens. At startup, a policy partitions the model layers into \emph{layer groups}: layers sharing the same format belong to one group and change format together, whereas layers needing different formats---such as sensitive versus insensitive layers in KVTuner~\cite{survey_kvtuner}, or global-attention versus sliding-window layers (\autoref{sec:eval-generality})---form separate groups. The assignment $A$ maps token block $b$ in layer group $g$ to one format $f$ from the policy's declared format set $\mathcal{F}$:
\begin{equation}
A(b,g) = f, \qquad f \in \mathcal{F}.
\label{eq:format-model}
\end{equation}
Because $A$ assigns one format per page, this design splits the four dimensions at the page boundary: $A(b,g)=f$ exposes inter-page choices across token blocks and layer groups to the backend for storage and routing, whereas intra-page choices across KV heads, K/V precisions, and channel groups stay encapsulated inside each format, transparent to the memory pool. Dynamic intra-page choices stay encapsulated too: policies that pick high-precision tokens per head at runtime, such as DiffKV~\cite{diffkv}, store tokens in fixed slots and record each token's chosen precision in per-page metadata, so each format keeps a single page size. Policies can further trade a slightly larger $\mathcal{F}$ for a smaller footprint by declaring formats with different high-precision quotas. Each policy registers only the few formats it uses at startup, such as $\{f_{\mathrm{BF16}}, f_{\mathrm{FP8}}, f_{\mathrm{mix}}\}$ in~\autoref{fig:format-model}, keeping $|\mathcal{F}|$ small and constant.

During serving, policies change format assignments through the asynchronous primitive $\mathit{convert}(B, G, f')$, which requests updating $A(b,g) \leftarrow f'$ for every block $b \in B$ and layer group $g \in G$. The call is non-blocking; the backend publishes the updated mapping at an inference step boundary once new pages are ready and source bindings remain valid (\autoref{sec:design-slab}). New KV entries start in the \emph{write format} via the engine's native write path. Supported conversions are declared at startup as a directed acyclic graph (DAG), where each edge $f \to f'$ means the producer of $f'$ accepts $f$ and uses no higher precision for any head or component. Because conversions release source pages to reclaim memory, they are one-way along this DAG. Policies select blocks by request and token range, leaving physical placement to the backend.

Policies trigger conversions via $\mathit{observe}(\sigma)$, which exposes a standard, policy-agnostic set of external and internal signals defined by \textsc{Allotrope}. External signals arrive with incoming requests, exposing prompt/output tokens and chat-segment tags as in TriAxialKV~\cite{triaxialkv}. Internal signals come from the serving engine in three categories: request lifecycle events such as admission, prefill end, preemption, and completion in KIVI~\cite{kivi}; cache state including block formats, sharing state, and capacity; and model statistics such as token- or block-level attention scores in DiffKV~\cite{diffkv} (\autoref{sec:implementation}). The policy frontend invokes both primitives asynchronously with model execution. For signals too large to return to the frontend, such as per-token attention scores after prefill, a policy registers a composed primitive $\mathit{convert}(B, G, f', \mathit{when}{=}\mathit{observe}(\sigma))$ once; when $\sigma$ fires, the producer of $f'$ quantizes the blocks inside the engine at the end of that step, avoiding copying large tensors from the engine's worker to the policy frontend and waiting for a follow-up $\mathit{convert}$ call.

An example policy combining the four dimensions illustrates how these pieces fit together (\autoref{fig:format-model}). For an $n$-layer model, it declares two layer groups---$g_0$ for layer~$0$ and $g_1$ for layers~$1$ to~$n-1$---and three formats: the write format $f_{\mathrm{BF16}}$, $f_{\mathrm{FP8}}$, and a mixed format $f_{\mathrm{mix}}$ that keeps two sensitive heads per layer in BF16 and stores the remaining heads in K4V2 (INT4 keys and INT2 values). Layer~$0$ stays in BF16. In $g_1$, once $\mathit{observe}$ reports that block $b$ is full, the policy issues $\mathit{convert}(\{b\}, \{g_1\}, f_{\mathrm{FP8}})$ for the first two blocks and $\mathit{convert}(\{b\}, \{g_1\}, f_{\mathrm{mix}})$ for later blocks, leaving the newest active block in BF16. Calibration, such as identifying sensitive layers and heads, remains on the policy side.

\subsection{Unified Slab Storage for Heterogeneous KV Caches}
\label{sec:design-slab}

To store variable-size pages in one pool while adapting to dynamic per-format demand without breaking paged cache management in serving engines, \textsc{Allotrope} pairs a slab-based KV memory pool with a virtual page table (VPT).

\begin{figure}[t]
\centering
\includegraphics[width=\columnwidth]{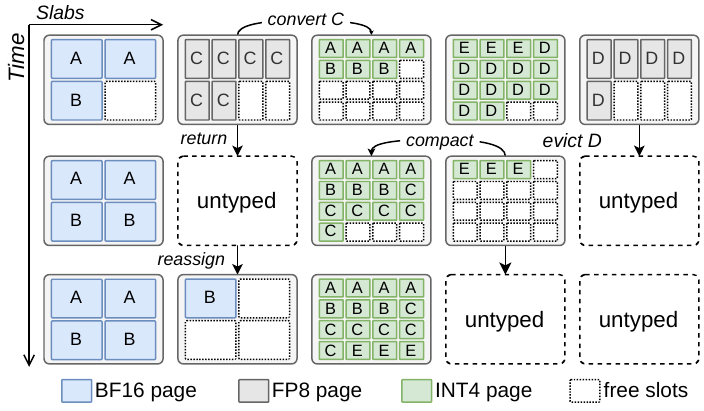}
\caption{Physical slab layout in the KV memory pool over time (A--E denote requests). Conversions, evictions, and compaction return emptied slabs to the untyped pool for cross-format reuse.}
\label{fig:slab-pool}
\end{figure}

\textsc{Allotrope} divides the engine's KV memory pool into equal-sized slabs~\cite{bonwick94slab} of size $S$. Each slab is either untyped or assigned to one format $f$, holding $\lfloor S/P_f\rfloor$ pages, where $P_f$ is determined by format $f$'s page layout from the token block size, layer-group size, bit-widths, and metadata. The Slab Manager allocates free slots within slabs of format $f$ or assigns an untyped slab to $f$. Once its last page is freed, the slab returns its capacity to the untyped pool, letting other formats reuse that memory while remaining transparent to the serving engine and attention kernels (\autoref{fig:slab-pool}).

Choosing the slab size $S$ offline balances unused tail space at the end of each slab against the granularity of returning capacity to the untyped pool. One way to eliminate tail waste is to set $S$ to the least common multiple (LCM) of the page sizes; a similar solution is used by Jenga~\cite{jenga25}, where static architectural page sizes yield a small LCM. Under mixed-precision quantization, however, formats with per-group metadata and alignment padding rarely share small integer multiples. On Qwen3-32B, a two-format policy alone yields a 1.35~GiB (ZipCache) or 1.57~GiB (DiffKV) LCM, while mixing BF16, KIVI-K4V2, and DiffKV's format reaches 45.5~GiB---exceeding a 32~GiB KV pool. Such oversized slabs strand unused slots around live pages as asynchronous conversions shrink older pages, delaying capacity return across formats. \textsc{Allotrope} therefore selects $S$ from the pool budget $M$ and page sizes to trade tail waste against stranded slots:
\begin{align}
W(S) &= M\bmod S + \left\lfloor M/S\right\rfloor\max_{f\in \mathcal{F}}(S\bmod P_f) \notag\\
     &\quad + \bigl(|\mathcal{F}|-1\bigr)S, \label{eq:slab-waste}\\
S^\star &= \operatorname*{arg\,min}_{S} W(S). \label{eq:slab-size}
\end{align}

\noindent Recall $\mathcal{F}$ is the declared format set and $P_f$ is the page size of $f$ in $\mathcal{F}$; for clarity, we assume equal-sized layer groups, and otherwise count each pair of format and group size as a separate format. The objective $W(S)$ in~\autoref{eq:slab-waste} bounds total storage waste: its first two terms bound pool remainder and per-slab tail waste, while $(|\mathcal{F}|-1)S$ bounds stranded space below one slab per format, excluding the write format as new tokens can refill the stranded slots in its slabs. Offline, \textsc{Allotrope} searches aligned candidate slab sizes from $\max_f P_f$ to $M$ to minimize $W(S)$ (\autoref{eq:slab-size}), keeping total waste within 0.4--1.4\% (\autoref{sec:eval-mechanism}).

The VPT maps each engine-side logical block ID to its format and physical slot. When prefill or decode produces a new block, \textsc{Allotrope} adds a mapping from its logical block ID to the physical slot allocated by the Slab Manager. Whenever a page changes format or relocates to a new slot, \textsc{Allotrope} rewrites only the format tag and physical slot in the VPT, leaving the logical block ID untouched. The engine's execution block table receives the translated slots simultaneously, so attention kernels read physical addresses directly without consulting the VPT per step. Because logical block IDs stay invariant, PagedAttention allocation, continuous batching, and multi-turn prefix caching---whether backed by vLLM's block table or SGLang's radix tree---remain intact without engine changes. Meanwhile, the Slab Manager tracks physical capacity across formats and exposes a single count of allocatable write-format blocks to the engine, letting admission and eviction operate as if over a uniform pool.

Whole-slab compaction~\cite{rosenblum92lfs}  reclaims stranded slots in non-write formats, where freed slots sit unused because slabs fill only through conversion. When stranded slots exceed a threshold, \textsc{Allotrope} asynchronously evacuates the least utilized slab whose live pages fit into other slabs of that format without blocking inference, returning the emptied slab to the untyped pool once its old pages are released (\emph{compact} in \autoref{fig:slab-pool}). When compaction stops, the least utilized slab's live pages exceed the free slots across other slabs of that format, keeping stranded space below $S$ per non-write format and below $(|\mathcal{F}|-1)S$ in total (\autoref{eq:slab-waste}).

Because conversions and compaction run asynchronously while inference reads the cache, \textsc{Allotrope} writes new pages into newly allocated slots instead of overwriting live pages. Once the new pages are ready and their source mappings remain valid, it publishes the updated VPT entries atomically at an inference step boundary, leaving the VPT unchanged if an update fails or becomes stale, and releases old slots only after active reads finish, so each step observes every page in one consistent format. Because the VPT maps each logical block ID to a single physical slot, updating a converted block lets requests sharing a cached prefix read the same physical copy. \textsc{Allotrope} leaves the trade-off between sharing efficiency and per-request precision to policies, which can either share one format across matching prefixes or opt out of prefix sharing when per-request precision is required.

\subsection{Composable Attention over Heterogeneous Formats}
\label{sec:design-attention}

To compute attention efficiently over heterogeneous KV formats, \textsc{Allotrope} links two mechanisms behind a uniform consumer interface: a Mixed-Attention Wrapper that composes native libraries and custom kernels across formats, and a Query-Aware Dual-Path Consumer that keeps non-native formats fast across decode and prefill.

\begin{figure}[t]
\centering
\includegraphics[width=\linewidth]{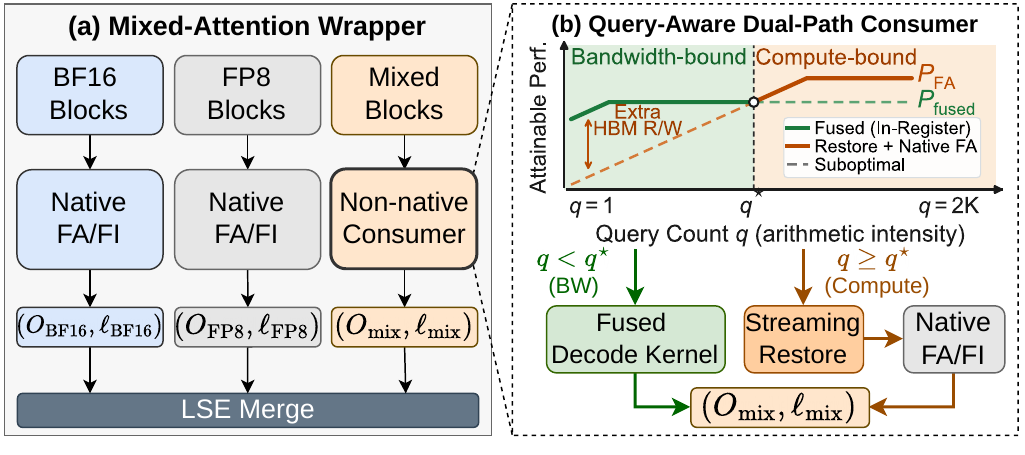}
\caption{Composable attention within one layer. (a)~Mixed-Attention Wrapper composing formats via $\mathit{consume}_f$ and LSE Merge. (b)~Dual-Path Consumer routing $q < q^\star$ to fused decode (\emph{Fused}) and $q \ge q^\star$ to streaming restore (\emph{Restore}).}
\label{fig:attention-decomposition}
\end{figure}

The Mixed-Attention Wrapper (\autoref{fig:attention-decomposition}(a)) decomposes attention by format and merges partial results into a mathematically equivalent output. Because attention decomposes across heads and tokens, \textsc{Allotrope} partitions computation across the four precision dimensions at distinct granularities. Layers execute sequentially in model order. Within each layer, attention is independent along the head dimension. For a mixed-format page (\autoref{fig:format-model}), the consumer dispatches native and non-native head groups to their respective kernels and reassembles the outputs in model order. Along the token dimension, tokens in different formats cannot be evaluated independently because they contribute to a single softmax normalization. Building on online softmax~\cite{milakov2018online,flashattention}, each consumer computes a locally normalized output $O_f$ and its log-sum-exp (LSE) $\ell_f$ over its format partition. Following Cascade Attention~\cite{flashinfercascade}, the wrapper rescales and combines these partial states into the exact result:
\begin{equation}
O = \frac{\sum_f \exp(\ell_f)\, O_f}{\sum_f \exp(\ell_f)},
\label{eq:attention-merge}
\end{equation}
where $f$ indexes visible formats. Because online softmax summarizes each partition in $(O_f, \ell_f)$, merging avoids materializing attention scores and directly reuses native kernels that already expose LSE values. Intra-head allocation marks the finest granularity of decomposition. Because asymmetric K/V precisions and channel groups lack direct native-kernel support, they cannot be split further by the wrapper and require a non-native consumer.

Each format integrates with the wrapper through a \emph{uniform consumer interface}, $\mathit{consume}_f(Q, B_f) \to (O_f, \ell_f)$. Given the step's queries $Q$ and format $f$'s page partition $B_f$, the consumer returns partial outputs and LSE values in the model's head order. %
At each inference step, the wrapper partitions visible blocks by format, invokes the corresponding native and custom consumers concurrently across CUDA streams, and merges $(O_f, \ell_f)$ via~\autoref{eq:attention-merge}. Because the wrapper depends only on this interface, policies sharing a format reuse the same consumer, while adding a format or upgrading its kernel leaves the wrapper and other formats untouched.

For native formats such as BF16, FP16, and FP8, a consumer directly invokes native libraries---FlashAttention~\cite{flashattention} and FlashInfer~\cite{flashinfer}, denoted FA/FI---to compute $(O_f, \ell_f)$. For non-native formats, a consumer has two basic execution strategies: restoring compressed pages to native formats to call FA/FI, or running a custom kernel directly over compressed pages (\autoref{fig:attention-decomposition}(b)). Neither path alone fits both decoding and prefill. Always restoring pages into HBM adds a full-precision write and read of the KV cache, creating the extra HBM R/W gap that undermines quantization's bandwidth advantage during decoding. Conversely, a custom kernel hits a lower compute ceiling $P_{\mathrm{fused}} < P_{\mathrm{FA}}$ during prefill: on-chip dequantization adds overhead, and custom kernels rarely match the Tensor Core throughput of native FA/FI. Since each loaded KV entry is reused across request $i$'s $q_i$ query tokens, $q_i$ governs arithmetic intensity. 

We therefore design a Query-Aware Dual-Path Consumer that compares $q_i$ against an offline-calibrated threshold $q^\star$ for the target hardware, model, and format to route each request onto the faster path. Bandwidth-bound requests ($q_i < q^\star$) run an \textbf{in-register fused decode kernel} (\emph{Fused}) that dequantizes pages on chip with zero HBM write-back. Compute-bound requests ($q_i \ge q^\star$) switch to \textbf{streaming restore + native FA/FI} (\emph{Restore}), dequantizing pages chunk by chunk into a fixed-size buffer and merging each chunk's FA/FI output via~\autoref{eq:attention-merge} to avoid large temporary tensors that shrink the KV pool. In a mixed batch, prefill requests use \emph{Restore} while co-batched decode requests stay on \emph{Fused}. Both paths return $(O_f, \ell_f)$ through $\mathit{consume}_f$, hiding the internal split from the wrapper.

This composable design simplifies both format extension and CUDA graph execution. Because prefill runs on native FA/FI, non-native consumers inherit library upgrades such as FlashAttention~2 to~3~\cite{dao2024flashattention2, shah2024flashattention3} without engineering custom prefill kernels across GPU generations; only decoding requires custom kernels, allowing new low-bit formats to share a reusable decode template (\autoref{sec:implementation}). Meanwhile, because the wrapper invokes a fixed set of declared format consumers followed by LSE merging, captured decode CUDA graphs remain static even as policies convert blocks across formats, letting the engine replay them without recapture and reuse attention plans across compatible steps.

%% file: sections/06_implementation.tex
\section{Implementation}
\label{sec:implementation}

\looseness=-1
We implement \textsc{Allotrope} in $\sim$17k Python and 2.4k C++/CUDA lines, separating an engine-agnostic core from thin adapters that attach to vLLM and SGLang without modifying upstream code. The vLLM adapter (1{,}685 Python lines) loads through vLLM's plugin mechanism to wrap block-pool allocation, worker initialization, and attention execution. The SGLang adapter (1{,}123 Python lines) registers a custom attention backend and hooks memory-pool allocation while leaving SGLang's radix-tree prefix matching and eviction logic unchanged. Grounded in our abstractions, design insights, and problem analysis, we used coding agents (Claude Code~\cite{anthropic2025claudecode} and Antigravity~\cite{antigravity}) to implement parts of the system under our supervision, with all generated code thoroughly reviewed and verified.

\textbf{Asynchronous frontend.} Policies query runtime signals via \emph{observe} and submit non-blocking \emph{convert} requests through Python or HTTP interfaces. For attention-score signals, \emph{observe} scores keys on demand over a small query window and normalizes them across formats with the global LSE values of~\autoref{eq:attention-merge}, so the attention matrix is never materialized. Workers execute \emph{convert} requests on a dedicated CUDA stream and atomically publish updated page mappings at the next step boundary, so policies never stall inference.

\textbf{Formats, consumers, and policy adapters.} Native formats (BF16, FP16, and FP8) invoke FlashAttention and FlashInfer directly through the uniform consumer interface. To support the nine mixed-precision policies evaluated in~\autoref{sec:evaluation}, we build ten non-native integer consumers from the Query-Aware Dual-Path Consumer template in~\autoref{sec:design-attention}. These consumers share a single 897-line parameterized CUDA decode kernel template (specialized by bit-width, group size, and packing layout) paired with a unified streaming-restore prefill path that reuses native attention kernels. Implementing the nine policies requires 7--253 Python lines per policy. Policies sharing the same formats reuse existing consumers directly; KVTuner and MiKV, for example, reuse KIVI consumers with zero new kernel code.

\begin{figure*}[t]
\centering
\includegraphics[width=0.95\textwidth]{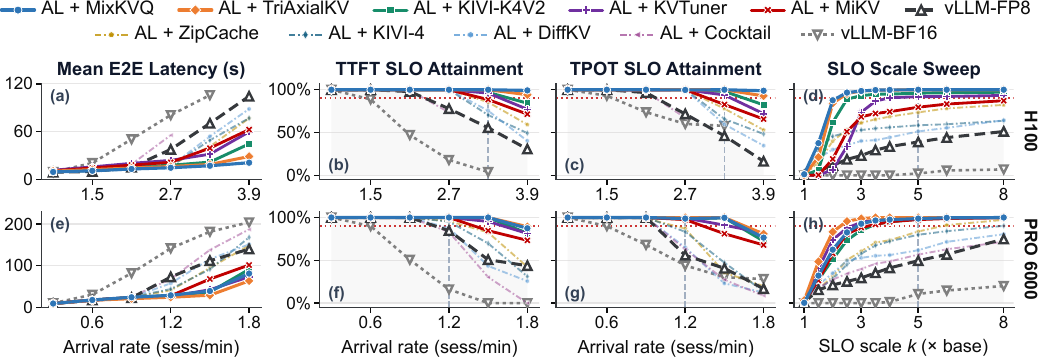}
\caption{Serving performance on H100-Cluster (top, Llama-3.3-70B, TP4) and PRO6000-Workstation (bottom, Qwen3-32B-FP8). AL denotes \textsc{Allotrope}. Panels (d, h) sweep joint SLO attainment across $k \in [1\times, 8\times]$ at 3.3 and 1.2~sessions/min; other panels use $k = 5\times$; red dotted lines mark 90\% SLO.}
\label{fig:eval-e2e}
\end{figure*}

%% file: sections/07_evaluation.tex
\section{Evaluation}
\label{sec:evaluation}
\label{sec:eval-setup}

\noindent\textbf{Testbeds.} We evaluate \textsc{Allotrope} on two hardware testbeds spanning GPU architectures and tensor-parallel settings, representing a multi-GPU data-center server and a single-GPU workstation-class configuration:

\begin{itemize}[nosep]
    \item \textbf{H100-Cluster}: 4$\times$NVIDIA H100 80~GB SXM5 GPUs (Hopper, SM90) interconnected via NVLink.
    \item \textbf{PRO6000-Workstation}: 1$\times$NVIDIA RTX~PRO~6000 96~GB GPU (Blackwell, SM120).
\end{itemize}

\textbf{Models, engines, and workloads.} We test four models spanning dense, Mixture-of-Experts (MoE)~\cite{fedus2022switch}, and sliding-window attention (SWA) architectures (\autoref{tab:eval-models}) on stock vLLM~v0.28.0~\cite{pagedattention} and SGLang~v0.5.10~\cite{zheng2024sglang}. Serving replays 610 multi-turn Codex SWE-bench~Pro sessions~\cite{inferact2026codex} (up to 64K tokens; avg.\ 15.6 turns, 58.5K tokens) with Poisson arrivals. Output quality evaluation runs greedy decoding on 400 BFCL-v3 Multi-Turn~\cite{patil2025bfcl} and 800 LongBench~\cite{bai2024longbench} tasks.

\begin{table}[t]
\centering
\caption{Testbeds, models, and main experiments.}
\label{tab:eval-models}
\begingroup\fontsize{7.8}{8.8}\selectfont
\setlength{\tabcolsep}{2.5pt}
\renewcommand{\arraystretch}{0.92}
\begin{tabular}{@{}lll@{}}
\toprule
\textbf{Testbed} & \textbf{Model} & \textbf{Main Experiments} \\
\midrule
H100-Cluster & Llama-3.3-70B (BF16, TP4)~\cite{grattafiori2024llama} & Serving, quality, breakdown \\
\midrule
PRO6000- & Qwen3-32B-FP8~\cite{yang2025qwen3} & Serving, quality, cross-engine \\
Workstation & Gemma-3-27B (Hybrid-SWA)~\cite{team2025gemma} & Model generality \\
 & Qwen3-30B-A3B-FP8 (MoE)~\cite{yang2025qwen3} & Model generality \\
\bottomrule
\end{tabular}
\endgroup
\end{table}

\begin{table*}[t]
\centering
\captionsetup{skip=3pt}
\caption{Output quality (\%, BFCL-v3 / LongBench) and official-repo comparisons. Bits~(B/L): effective KV bits; middle: $\Delta = \text{AL} - \text{Orig.}$ (pp) on 32B-BF16; right: 8B speedups (32 sessions, 48~GiB; geometric mean in Avg.); ``--'': no public code.}
\label{tab:eval-quality}
\begingroup\fontsize{7.5}{8.2}\selectfont
\setlength{\tabcolsep}{2.5pt}
\setlength{\aboverulesep}{1.5pt}
\setlength{\belowrulesep}{1.5pt}
\renewcommand{\arraystretch}{0.98}
\begin{tabular*}{\textwidth}{@{\extracolsep{\fill}}lcrrrrrrrrr@{}}
\toprule
 & & \multicolumn{2}{c}{\textbf{70B (BF16)}} & \multicolumn{2}{c}{\textbf{32B-FP8}} & \multicolumn{2}{c}{\textbf{vs.\ Orig.\ Quality ($\Delta$)}} & \multicolumn{3}{c}{\textbf{vs.\ Orig.\ Serving (8B)}} \\
\cmidrule(lr){3-4}\cmidrule(lr){5-6}\cmidrule(lr){7-8}\cmidrule(lr){9-11}
\textbf{System} & \textbf{Bits (B/L)} & \textbf{BFCL} & \textbf{LB} & \textbf{BFCL} & \textbf{LB} & \textbf{BFCL} & \textbf{LB} & \textbf{Tput} & \textbf{TTFT$\downarrow$} & \textbf{TPOT$\downarrow$} \\
\midrule
vLLM-BF16  & 16.0     & 22.5 & 40.7 & 35.8 & 36.4 & --     & --     & --             & --              & --             \\
vLLM-FP8   &  8.0     & 20.8 & 40.8 & 34.0 & 35.6 & --     & --     & --             & --              & --             \\
\midrule
AL + MixKVQ     & 3.9/4.4  & 27.3 & 39.9 & 35.3 & 35.9 & $+$0.8 & $+$0.6 & 32.1$\times$   &   14.1$\times$  & 26.8$\times$   \\
AL + KIVI-K4V2  & 3.8/4.7  & 18.3 & 40.5 & 24.8 & 35.6 & $-$1.5 & $+$0.2 & 14.5$\times$   &    786$\times$  &  1.5$\times$   \\
AL + KVTuner    & 3.7/4.3  & 20.8 & 40.7 & 32.0 & 35.6 & $+$6.8 & $+$0.9 & 27.7$\times$   & 1{,}286$\times$ &  3.2$\times$   \\
AL + KIVI-4     & 5.2/5.9  & 24.5 & 41.6 & 33.8 & 36.7 & $+$0.8 & $+$0.5 & 14.5$\times$   &    617$\times$  &  1.5$\times$   \\
AL + ZipCache   & 5.6/6.1  & 24.0 & 41.3 & 33.5 & 36.4 & $+$2.3 & $+$1.4 & 46.4$\times$   & 2{,}355$\times$ &  1.4$\times$   \\
AL + DiffKV     & 6.5/7.0  & 22.5 & 40.6 & 32.3 & 35.2 & $-$2.0 & $-$0.1 &  7.2$\times$   &    137$\times$  &  4.7$\times$   \\
AL + MiKV       & 3.8/4.7  & 20.5 & 41.2 & 26.5 & 35.5 & --     & --     & --             & --              & --             \\
AL + TriAxialKV & 4.5/5.9  & 22.0 & 40.4 & 31.0 & 36.2 & --     & --     & --             & --              & --             \\
AL + Cocktail   & 12.2/4.3 & 25.3 & 40.2 & 19.5 & 33.9 & --     & --     & --             & --              & --             \\
\midrule
\textbf{AL + Policies Avg.} & \textbf{5.5/5.3} & \textbf{22.8} & \textbf{40.7} & \textbf{29.9} & \textbf{35.7} & \textbf{$\boldsymbol{+}$1.2} & \textbf{$\boldsymbol{+}$0.6} & \textbf{19.9$\boldsymbol{\times}$} & \textbf{376$\boldsymbol{\times}$} & \textbf{3.3$\boldsymbol{\times}$} \\
\bottomrule
\end{tabular*}
\endgroup
\end{table*}

\textbf{Baselines and policies.} We compare against stock vLLM and SGLang with both BF16 and FP8 KV caches. On \textsc{Allotrope}, we evaluate nine representative mixed-precision KV cache policies from recent literature, spanning the four dimensions in~\autoref{sec:motivation-precision}: MixKVQ~\cite{survey_mixkvq}, TriAxialKV~\cite{triaxialkv}, KIVI-K4V2, KIVI-4~\cite{kivi}, KVTuner~\cite{survey_kvtuner}, MiKV~\cite{survey_mikv}, ZipCache~\cite{survey_zipcache}, DiffKV~\cite{diffkv}, and Cocktail~\cite{cocktail}.

\textbf{Metrics.} For serving performance, we report the maximum arrival rate sustaining 90\% TTFT, TPOT and joint SLO attainment. Following prior serving systems~\cite{yu2026prism,agrawal2024sarathi}, we establish SLOs for each testbed anchored to low-load vLLM-FP8 P95 latencies (1.22~s / 23.3~ms on H100-Cluster; 4.30~s / 33.1~ms on PRO6000-Workstation) and apply a uniform scale $k$, ranging from $[1\times, 8\times]$, $k = 5\times$ by default. We also report P90 TTFT/TPOT, mean E2E latency, throughput over a 5--10~min post-warmup window, and output quality on downstream BFCL-v3~\cite{patil2025bfcl} and LongBench~\cite{bai2024longbench} benchmarks.

\subsection{Serving Performance}
\label{sec:eval-e2e}

\textbf{Performance across arrival rates.} We first evaluate system performance under varying arrival rates. At low arrival rates where live KV caches fit in the memory pool, the mean latency of \textsc{Allotrope} systems stays close to stock vLLM baselines (\autoref{fig:eval-e2e}(a, e)). As arrival rates increase, stock vLLM baselines see higher E2E latency and fail to sustain SLO attainment (\autoref{fig:eval-e2e}(b, c, f, g)). Meanwhile, eight out of nine \textsc{Allotrope} systems outperform stock baselines with up to 4.9$\times$ and 3.8$\times$ lower latency than vLLM-FP8 on H100-Cluster and PRO6000-Workstation, respectively, supporting up to 1.84$\times$ and 1.76$\times$ higher arrival rates than vLLM-FP8 at 90\% TTFT and TPOT attainment across the two testbeds.

\textsc{Allotrope} turns compression into serving gains via its two backend designs: unified slab storage shares KV memory across formats while preserving prefix caching to keep more sessions resident, and composable attention keeps decode and prefill fast over mixed-precision pages. Together, they cut P90 TTFT by up to 53.2$\times$ and P90 TPOT by up to 6.05$\times$ relative to vLLM-FP8 on H100-Cluster, and by up to 12.9$\times$ and 4.64$\times$ on PRO6000-Workstation. Since \textsc{Allotrope} faithfully runs policies on a shared backend, gains vary by policy: Cocktail trails vLLM-FP8 on H100-Cluster because its FP16 segments and Contriever~\cite{izacard2022unsupervised} shrink the KV pool.

\begin{figure*}[t]
\centering
\includegraphics[width=0.95\textwidth]{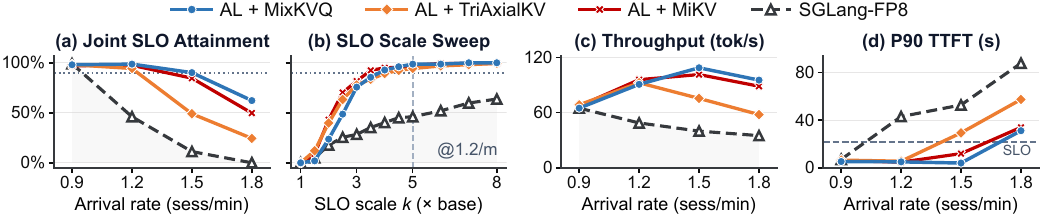}
\caption{Qwen3-32B-FP8 serving on SGLang~v0.5.10 under the same Codex traces and $k = 5\times$ SLO of~\autoref{fig:eval-e2e}.}
\label{fig:eval-sglang}
\end{figure*}

\textbf{SLO scale sensitivity.} We also evaluate system performance under different SLO tolerances (\autoref{fig:eval-e2e}(d, h)). From $1\times$ to $8\times$ the base SLO, most policies on the \textsc{Allotrope} backend stay ahead of stock vLLM baselines. Leading policies reach 90\% joint SLO attainment at around $k = 2\times$, whereas vLLM-FP8 stays at 51.2\% on H100-Cluster and 74.8\% on PRO6000-Workstation even at $k = 8\times$ and reaches 90\% only at $k = 26.8\times$ and $9.67\times$, allowing \textsc{Allotrope} to meet up to 13.1$\times$ and 4.4$\times$ tighter SLOs.

\textbf{Comparison with original implementations.} Most original implementations lack tensor parallelism, continuous batching, or prefix caching, preventing them from running the multi-GPU setup of~\autoref{fig:eval-e2e}. On single-GPU multi-turn serving (Qwen3-8B, 32 concurrent sessions;~\autoref{tab:eval-quality}, right), \textsc{Allotrope} achieves 7.2--46.4$\times$ higher throughput and a 376$\times$ geometric-mean TTFT reduction across the six policies with official repositories. Even against vLLM-based DiffKV~\cite{diffkv}, which already uses paged storage and continuous batching, \textsc{Allotrope} still delivers 7.2$\times$ higher throughput and 4.7$\times$ lower TPOT by preserving prefix caching and avoiding slow custom decode paths.

\subsection{Output Quality}
\label{sec:eval-quality}

We evaluate output quality along two axes (\autoref{tab:eval-quality}): faithfulness to official implementations and accuracy relative to full-precision baselines on both BFCL-v3 and LongBench.

Across the six policies with official repositories, porting them to \textsc{Allotrope} preserves original output quality without statistically significant drops (one-sided paired McNemar/Wilcoxon tests, all $p \ge 0.175$), averaging $+1.2$~pp on BFCL-v3 and $+0.6$~pp on LongBench (\autoref{tab:eval-quality}, middle). \textsc{Allotrope} even scores 1.4~pp higher on LongBench for ZipCache and 6.8~pp higher on BFCL-v3 for KVTuner (matching vLLM-BF16), because its shared page-level formats quantize pages locally instead of whole sequences and avoid coarse 2-bit rounding in original implementations.

Compared to full-precision vLLM-BF16, most policies on \textsc{Allotrope} preserve accuracy on Llama-3.3-70B, with an average difference of $+0.3$~pp on BFCL-v3 and $0.0$~pp on LongBench~(\autoref{tab:eval-quality}, left). Their accuracy on LongBench also remains stable on Qwen3-32B-FP8, within 1.2~pp of vLLM-BF16 except for Cocktail. However, on the tool-calling BFCL-v3 benchmark with Qwen3-32B-FP8, accuracy diverges: KIVI-K4V2, MiKV, and Cocktail drop by 9.3--16.3~pp. At the same 3.7--4.4-bit budget, MixKVQ and KVTuner stay close to vLLM-BF16 by protecting sensitive channels or layers. Because low-bit accuracy varies with model precision and task sensitivity, serving systems need a shared backend like \textsc{Allotrope} to support diverse policies.

\subsection{Generality}
\label{sec:eval-generality}

\textbf{Across serving engines.} We next evaluate \textsc{Allotrope} on SGLang to test engine generality: unlike vLLM's block tables, SGLang indexes shared prefixes with a radix tree. Because the VPT decouples physical placement from logical block IDs, \textsc{Allotrope} compresses resident pages beneath the tree without modifying SGLang's cache management. A radix tree adds no KV capacity, so SGLang-FP8 still evicts cached pages under load and saturates (\autoref{fig:eval-sglang}). Meanwhile, \textsc{Allotrope} sustains 1.29--1.58$\times$ higher 90\%-SLO arrival rates than SGLang-FP8, delivering up to 2.73$\times$ higher throughput and 13.2$\times$ lower P90 TTFT.

\begin{figure}[t]
\centering
\includegraphics[width=0.92\linewidth]{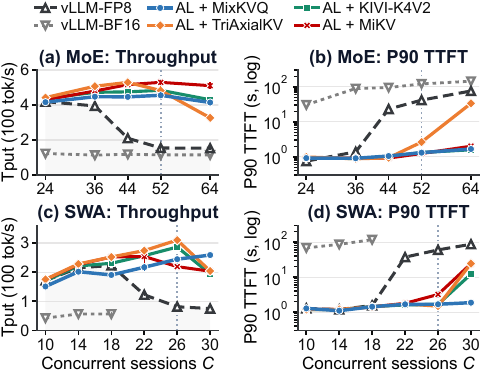}
\caption{Serving (a, b)~Qwen3-30B-A3B-FP8 (MoE) and (c, d)~Gemma-3-27B (Hybrid-SWA) under fixed concurrency $C$.}
\label{fig:eval-arch}
\end{figure}

\textbf{Across model architectures.} Qwen3-30B-A3B-FP8 (sparse MoE, 3B/30B active parameters) tests \textsc{Allotrope} in two ways. First, light FFN compute leaves little room to hide cost; before saturation, \textsc{Allotrope} matches or slightly outperforms vLLM-FP8 (\autoref{fig:eval-arch}(a)), showing little execution overhead. Second, low per-token compute makes memory the bottleneck: once KV memory fills, keeping compressed prefixes resident delivers up to 3.43$\times$ higher throughput and cuts P90 TTFT from 41.4~s to 1.2--2.6~s (\autoref{fig:eval-arch}(b)).

Hybrid sliding-window models manage KV caches differently across layers: Gemma-3-27B keeps a fixed recent window in 52 layers and full history in 10 global layers. As concurrency grows, global layers remain the main KV memory bottleneck and benefit from compression; in contrast, window layers stay small and turn over quickly, so compressing them adds conversion overhead for little gain. \textsc{Allotrope}'s layer-group abstraction handles this split without modifying policies, compressing only global layers while keeping sliding-window layers in native FP8 within the shared slab pool. Even with uncompressed window layers, \textsc{Allotrope} sustains up to 3.81$\times$ higher throughput than vLLM-FP8 and cuts P90 TTFT by up to 46.5$\times$ (\autoref{fig:eval-arch}(c, d)).

\textbf{Across workloads.} To verify that \textsc{Allotrope}'s gains are not workload-specific and do not come solely from the serving engine's prefix caching, we serve single-turn 4K-prompt, 4K-output reasoning requests across concurrency $C$ without prefix caching (\autoref{tab:eval-singleturn}). At $C{=}24$, where live caches fit in the pool, MiKV and KVTuner on \textsc{Allotrope} already surpass vLLM-FP8 by 4--6\% as fused decode kernels cut memory traffic. At a higher $C$, active caches overflow vLLM-FP8's pool, forcing up to 29 preemptions and stalling throughput. In contrast, KVTuner, KIVI-K4V2, and MiKV compress pages during decoding to avoid preemptions, reaching 1.62--1.70$\times$ vLLM-FP8 throughput while cutting mean TPOT and E2E latency by up to 29.0\% and 25.8\%. Long-output reasoning workloads therefore also benefit from policies on \textsc{Allotrope}.

\begin{table}[t]
\centering
\captionsetup{skip=3pt}
\caption{Performance on decode-heavy workload on Qwen3-32B-FP8 without prefix caching across concurrency $C$.}
\label{tab:eval-singleturn}
\begingroup\fontsize{7.5}{8.4}\selectfont
\setlength{\tabcolsep}{2pt}
\setlength{\aboverulesep}{1.5pt}
\setlength{\belowrulesep}{1.5pt}
\renewcommand{\arraystretch}{0.95}
\begin{tabular*}{\linewidth}{@{\extracolsep{\fill}}lrrrrrr@{}}
\toprule
 & \multicolumn{3}{c}{\textbf{Throughput (tok/s)}} & \multicolumn{3}{c}{\textbf{At $\boldsymbol{C{=}80}$}} \\
\cmidrule(lr){2-4}\cmidrule(lr){5-7}
\textbf{System} & \textbf{$\boldsymbol{C{=}24}$} & \textbf{$\boldsymbol{C{=}64}$} & \textbf{$\boldsymbol{C{=}80}$} & \textbf{TPOT(ms)} & \textbf{E2E(s)} & \textbf{Preempt} \\
\midrule
vLLM-BF16        & 435          &   463            &   439            & 79.2          & 486          & 54         \\
vLLM-FP8         & 573          &   753            &   743            & 80.2          & 349          & 29         \\
\midrule
AL + KVTuner          & 595          & 1{,}180          & \textbf{1{,}261} & \textbf{56.9} & \textbf{259} & \textbf{0} \\
AL + KIVI-K4V2        & 561          & \textbf{1{,}181} & 1{,}255          & 57.7          & 260          & \textbf{0} \\
AL + MiKV             & \textbf{610} & 1{,}113          & 1{,}203          & 60.0          & 272          & \textbf{0} \\
\bottomrule
\end{tabular*}
\endgroup
\end{table}

\subsection{Analysis of Key Mechanisms}
\label{sec:eval-mechanism}

\begin{figure}[t]
\centering
\includegraphics[width=\linewidth]{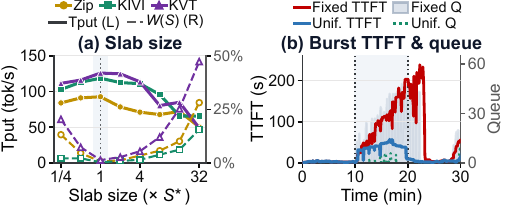}
\caption{(a)~Output throughput and slab waste $W(S)$ across slab sizes on Qwen3-32B-FP8, Pro~6000. (b)~P90 TTFT and waiting queue during a 10-min request burst (shaded) on H100-Cluster.}
\label{fig:eval-slab}
\end{figure}

\begin{figure}[t]
\centering
\includegraphics[width=\linewidth]{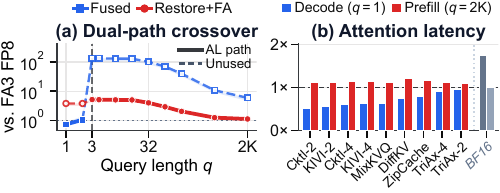}
\caption{Dual-path attention on H100~SM90. (a)~Latency vs.\ query length $q$ ($L=40$K); solid lines show \textsc{Allotrope}'s path. (b)~Attention latency vs.\ FA3~FP8 across nine formats.}
\label{fig:eval-dual-path}
\end{figure}

We next evaluate \textsc{Allotrope}'s slab pool and dual-path consumer to show why each mechanism is necessary.

\textbf{Unified slab storage.} \autoref{fig:eval-slab}(a) validates our offline slab-size selection in~\autoref{eq:slab-size}. ZipCache, KIVI-K4V2, and KVTuner each reach their highest throughput at the selected slab size $S^\star$, where total memory waste $W(S^\star)$ stays within 0.4--1.4\%. Smaller slabs inflate tail waste, while larger ones up to $32S^\star$ strand unused slots across formats, shrinking usable KV capacity and cutting throughput by 1.8--2.6$\times$.

To test whether unified slab storage can quickly reallocate capacity under dynamic format demand, we inject a 10-minute burst of requests on Llama-3.3-70B with TriAxialKV (\autoref{fig:eval-slab}(b)). Even the best offline-tuned partitioning fills its BF16 partition while other partitions cannot yield space, forcing requests to queue. Our unified pool instead expands BF16 capacity by 3.63$\times$ on demand and reclaims it afterward, cutting burst P90 TTFT by 3.6$\times$ with fewer queued requests.

\textbf{Dual-path consumer.} As discussed in~\autoref{sec:design-attention}, no single attention path serves both decode and incremental prefill efficiently. At small query counts, attention is memory-bound and restoring compressed KV pages to HBM adds costly traffic; as query count grows, attention becomes compute-bound and favors native kernels. \autoref{fig:eval-dual-path}(a) measures this crossover at $q^\star=3$ on H100: fused decode runs 5.2$\times$ faster than streaming restore at $q=1$, whereas streaming restore wins for $q \ge 3$. Dispatching at this threshold lets \textsc{Allotrope} track the faster path in both phases. Across nine non-native formats, fused decode outperforms FA3~FP8 at 0.53--0.96$\times$ latency, while streaming restore keeps prefill overhead small within 1.11--1.22$\times$ FA3~FP8 (\autoref{fig:eval-dual-path}(b)).

\subsection{Ablation and Breakdown}
\label{sec:eval-ablation}

\begin{figure}[t]
\centering
\includegraphics[width=\linewidth]{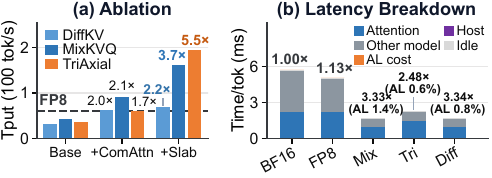}
\caption{(a)~Component ablation on Qwen3-32B-FP8 ($C=18$). (b)~Per-token latency breakdown on Llama-3.3-70B TP4 ($C=32$).}\label{fig:ablation-breakdown}
\end{figure}

\textbf{Ablation study.} We conduct an ablation study on Qwen3-32B-FP8 to quantify each component's contribution in \autoref{fig:ablation-breakdown}(a). Starting from \emph{Base} with equal static partitions and per-step restoration plus native kernels, \emph{+ComAttn} isolates how much attention execution overhead limits throughput, whereas \emph{+Slab} tests how much dynamic sharing across formats turns compression into usable KV capacity. We evaluate three policies across distinct compression regimes: conservative two-format DiffKV, aggressive two-format MixKVQ, and three-format TriAxialKV. Enabling \emph{+ComAttn} yields a 1.7--2.1$\times$ speedup over \emph{Base}, matching or exceeding vLLM-FP8, as the dual-path consumer selects the faster path by query count, preventing a slow attention path from stalling serving.

Adding \emph{+Slab} yields different gains across policies. Three-format TriAxialKV benefits the most because static partitioning gives only about one-third of the pool to its 2-bit pages even though they hold 79.2\% of the cache. Unifying the pool therefore lifts TriAxialKV's hit rate from 40.4\% to 93.8\% for an incremental 3.17$\times$ speedup. Meanwhile, DiffKV improves only slightly because its 6.5--7.0-bit footprint still overflows the unified pool at 18 sessions, raising its hit rate from 32.3\% to 39.5\% for a 1.12$\times$ gain. Together, both components reach 2.2--5.5$\times$ speedup over \emph{Base}: composable attention removes per-step execution overhead, while unified slab pooling turns multi-format compression into usable capacity.

\textbf{Latency breakdown.} To quantify \textsc{Allotrope}'s runtime overhead, we profile Llama-3.3-70B TP4 with NVIDIA Nsight Systems~\cite{nsightsystems} and split latency into five critical-path components (\autoref{fig:ablation-breakdown}(b)). Across MixKVQ, TriAxialKV, and DiffKV, exposed \textsc{Allotrope} GPU cost---covering page quantization, policy statistics, and cross-format LSE merges---takes only 0.6--1.4\% of per-token time. Host-side routing,
VPT updates, and slab reclamation overlap with GPU execution, keeping exposed host time under 0.8\%. Overall, \textsc{Allotrope}'s abstraction and asynchronous cache management add little overhead to the serving critical path.

%% file: sections/08_related_work.tex
\section{Related Work}
\label{sec:related-work}

\textbf{Heterogeneous cache storage.} Moving beyond uniform paged blocks~\cite{pagedattention, zheng2024sglang}, recent systems manage variable-size KV pages~\cite{jenga25, diffkv, minimakv, prabhu2025vattention}. Jenga~\cite{jenga25} handles static architectural heterogeneity via two-level allocation on a least common multiple (LCM) page size, but runtime quantized pages with metadata and alignment rarely share small multiples, making the LCM impractical (\autoref{sec:design-slab}). DiffKV~\cite{diffkv} shares physical pages across precisions via parallel compaction, yet couples layout and execution to one policy. \textsc{Allotrope} pairs a format abstraction (\autoref{sec:design-format}) with slab pooling and virtual page tables (\autoref{sec:design-slab}) to share GPU memory across arbitrary page sizes without an LCM.

\textbf{Quantized serving and KV quantization.} Quantized serving engines co-design low-bit linear layers with uniform INT4 KV caches: Atom~\cite{zhao2024atom} pairs W4A4 GEMMs and FP16 outliers with group-wise KV4, while QServe~\cite{qserve} combines W4A8 progressive quantization and SmoothAttention with per-token KV4. Mixed-precision KV policies instead vary precision across cache dimensions~\cite{kivi, survey_kvquant, survey_skvq, survey_zipcache, zandieh2025qjl, survey_aquakv, survey_kvtuner, survey_mixkvq}, yet standalone designs rarely achieve serving speedups~\cite{gao2025rethinking}. Orthogonal to weight and activation quantization (\autoref{sec:evaluation}), \textsc{Allotrope} provides a shared serving backend for dynamic mixed-precision KV caches, subsuming uniform INT4 as a static single-format case.

\textbf{Offloading and hierarchical KV caching.} Offloading systems extend KV capacity beyond GPU HBM through tiered placement and cross-stage transfer. Single-node systems such as FlexGen~\cite{flexgen}, InfiniGen~\cite{infinigen}, ShadowKV~\cite{sun2025shadowkv}, LeoAM~\cite{sun2025breaking}, and HillInfer~\cite{sun2026hillinfer} place cold KV tensors in lower-tier storage and selectively prefetch active entries during generation, whereas hierarchical cache layers and disaggregated serving systems such as CachedAttention~\cite{gao2024cachedattention}, LMCache~\cite{lmcache}, and Mooncake~\cite{mooncake} share and migrate KV blocks across requests, memory tiers, and prefill--decode stages~\cite{patel2024splitwise, yao2025cacheblend, xie2026strata}. These approaches trade external capacity and transfer latency for reduced recomputation. \textsc{Allotrope} is orthogonal, maximizing effective KV capacity within GPU HBM through runtime quantization; when paired with offloading, storing and transferring compressed low-bit pages can further shrink PCIe, storage, and network transfer volume.

%% file: sections/09_conclusion.tex
\section{Conclusion and Future Work}
\label{sec:conclusion}

In this paper, we present \textsc{Allotrope}, a unified layer that decouples mixed-precision KV cache policies from LLM serving engines. \textsc{Allotrope} achieves this via a format abstraction, a dynamic slab-based pool, and a composable query-aware attention backend behind a thin adapter.

This decoupled design enables two directions for future work. First, beyond standard paged KV caches such as grouped query~\cite{gqa} and sliding window attention~\cite{team2025gemma}, our abstractions can extend to emerging state representations, including compressed latent KV caches~\cite{deepseekv2} and hybrid recurrent or linear attention states~\cite{gu2024mamba, lenz2025jamba}. Second, pairing the precision transitions with tiered offloading enables bidirectional precision control: retaining higher precision copies in host memory or SSD while serving quantized GPU pages expands capacity beyond HBM and supports reversible precision upgrades.